\documentclass[12pt]{article}
\usepackage[T1]{fontenc}
\usepackage[utf8]{inputenc}
\usepackage{lmodern}
\SetSymbolFont{largesymbols}{normal}{OMX}{cmex}{m}{n}
\usepackage{jheppub}

\usepackage{amssymb,amsfonts}
\usepackage{parskip}

\usepackage{natbib}
\setcitestyle{square, comma, numbers, compress}
\usepackage{wrapfig}
\usepackage{epsfig}
\usepackage{float}
\usepackage{placeins}
\usepackage{dsfont}
\usepackage{arydshln}
\usepackage{caption}
\usepackage{todonotes}
\usepackage{extarrows}
\usepackage{tensor}
\usepackage{slashed}
\usepackage{enumitem}
\usepackage{mathtools}

\usepackage{xcolor}
\usepackage{tikz}
\usetikzlibrary{arrows.meta,positioning,calc,decorations.pathmorphing}
\usetikzlibrary{3d}
\usetikzlibrary{calc, decorations.markings}

\pgfkeys{/tikz/.cd, view angle/.initial=0, view angle/.store in=\picangle}

\tikzset{
    horizontal/.style={y={(0,sin(\picangle))}},
    vertical at/.style={x={([horizontal] #1:1)}, y={(0,cos(\picangle)cm)}},
    every label/.style={font=\tiny, inner sep=1pt},
    shorten/.style={shorten <=#1, shorten >=#1},
    shorten/.default=3pt,
    ->-/.style={decoration={markings, mark=at position #1 with {\arrow{>}}}, postaction={decorate}},
    ->-/.default=0.5,
    dark plane/.style={rotate around x=\angledp,canvas is xy plane at z=0,draw=cyan,fill=cyan!25},
}

\newcommand{\WittenTree}{\vcenter{\hbox{\begin{tikzpicture}[scale=0.85, every node/.style={font=\small}]
  \draw (0,0) circle (1.2);
  \draw (-1.2,0) -- node[above] {$\phi_3$} (1.2,0);
  \fill (-1.2,0) circle (1.5pt) (1.2,0) circle (1.5pt);
\end{tikzpicture}}}}
\newcommand{\WittenLoop}{\vcenter{\hbox{\begin{tikzpicture}[scale=0.85, every node/.style={font=\small}]
  \draw (0,0) circle (1.2);
  \draw (-1.2,0) -- node[above] {$\phi_3$} (-0.4,0);
  \draw (0.4,0) -- node[above] {$\phi_3$} (1.2,0);
  \draw (0,0) circle (0.4);
  \node[above] at (0,0.4) {$\phi_1$};
  \node[below] at (0,-0.4) {$\phi_2$};
  \fill (-1.2,0) circle (1.5pt) (1.2,0) circle (1.5pt);
  \fill (-0.4,0) circle (1.2pt) (0.4,0) circle (1.2pt);
\end{tikzpicture}}}}

\newcommand{\nn}{\nonumber}

\newcommand{\DT}{\text{DT}}

\newcommand{\R}{{\mathds R}}

\newcommand{\cO}{\mathcal{O}}

\newcommand{\olambda}{\overline{\lambda}}
\newcommand{\oDelta}{\overline{\Delta}}

\def\lae{\mathrel{\mathop{\smash{\lower .5 ex \hbox{$\stackrel<\sim$}}}}}
\def\lae{\mathrel{\mathop{\smash{\lower .5 ex \hbox{$\stackrel>\sim$}}}}}

\title{Extremal Couplings and Scale Separation in AdS}
\preprint{\texttt{Imperial-TP-2026-RM-2}}
\author{Rishi Mouland}

\affiliation{Abdus Salam Centre for Theoretical Physics, \\Imperial College London, London SW7 2AZ, UK}

\emailAdd{r.mouland@imperial.ac.uk}

\abstract{
A consistency condition has been proposed, which under certain assumptions forbids  `extremal' cubic couplings---ones for which the operator dimensions obey $\Delta_1 + \Delta_2 = \Delta_3$---in the AdS EFT of a large $N$ CFT. This has been in turn applied as a non-trivial constraint on scale-separated AdS vacua of string theory. In this note, we first adapt two closely related analyses to show that such couplings are in fact innocuous, and just induce non-trivial mixing between naive single and double particle operators. We then revisit the argument for the consistency condition, and show that with its gap filled, it provides a third, independent derivation of this same mixing phenomenon.
}

\begin{document}
\pagestyle{plain} \setcounter{page}{1}
\newcounter{bean}
\baselineskip16pt \setcounter{section}{0}

\maketitle

\section{Introduction}

Recently, a consistency condition has been proposed on the compatibility of an EFT in AdS with a dual holographic description \cite{Maldacena:1997re,Gubser:1998bc,Witten:1998qj} given by a family of large $N$ CFTs \cite{Bobev:2025yxp}. The setup is as follows. One considers a two-derivative gravitational effective theory in $(d+1)$ dimensions, coupled to a finite number of matter fields of spin up to $3/2$. Focussing on the scalar fields, one arrives at the following effective action expanded up to cubic order,
\begin{align}
 S = \eta\int d^{d+1}x \sqrt{g} \bigg(&- R - d(d-1) + \sum_{i}\left(\frac{1}{2} (\partial_\mu \phi_i)^2  + \frac{1}{2}m_i^2 \phi_i^2\right)\nn\\
 &\,\, + \sum_{i,j,k} \left(\frac{1}{6} c_{ijk} \phi_i \phi_j \phi_k + \frac{1}{2}d_{ijk}\phi_i \partial_\mu \phi_j \partial^\mu \phi_k\right)  + \dots \bigg)\,,
\label{eq: EFT}
\end{align}
where we set the AdS scale $L=1$, and $\eta = \frac{1}{16\pi G_N}$ is the inverse gravitational coupling. Here, the masses $m_i$ and the cubic couplings $c_{ijk},d_{ijk}$ do not scale with $\eta$, and we take $c_{ijk}$ to be totally symmetric and $d_{ijk}$ to be symmetric in its last two indices.

Let us then assume that this EFT can be UV completed to a consistent theory of quantum gravity, with the AdS vacuum dual to a sequence of CFTs of central charge $c\sim \eta \gg 1$. In particular the field $\phi_i$ is dual to a scalar operator of conformal dimension
\begin{align}
  \overline{\Delta}_i = \Delta_i + \dots\,, 
\end{align}
where the ellipsis denotes corrections that vanish as $c\to \infty$, while the `free' scaling dimension $\Delta_i$ satisfies
\begin{align}
  m_i^2 = \Delta_i (\Delta_i - d)\,.
\end{align}
We will commonly use a bar to denote exact quantities like $\overline{\Delta}_i$, which are corrected relative to $\Delta_i$ at finite $c$. 

The consistency condition of \cite{Bobev:2025yxp} then has to do with when the masses of three scalar fields, say $\phi_1$, $\phi_2$ and $\phi_3$, are precisely such that their free conformal dimensions satisfy
\begin{align}
  \Delta_3 = \Delta_1 + \Delta_2 + 2n,\qquad n=0,1,\dots\,,
\end{align}
which is said to be an extremal ($n=0$) or super-extremal ($n>0$) arrangement. It has long been appreciated that this scenario is at least subtle, and at worst fatal, due to a divergence in the $\langle \phi_1\phi_2 \phi_3 \rangle$ cubic Witten diagram as the scaling dimensions approach these (super-)extremal arrangements \cite{Lee:1998bxa,Arutyunov:1999en,DHoker:1999jke}.\footnote{There are also divergences at so-called shadow-extremal arrangements $\Delta_1 + \Delta_2 + \Delta_3 = d-2n$, $n=0,1,\dots $, which were also discussed in \cite{Castro:2024cmf}, but which won't play a role in this work.}

In \cite{Bobev:2025yxp}, it is argued that the EFT \eqref{eq: EFT} is incompatible with large $N$ factorisation---equivalently, the property that the dual CFT should in the limit $c\to \infty$ approach a generalised free field theory \cite{Heemskerk:2009pn,El-Showk:2011yvt}---unless one has for any $n\in \{0,1,\dots\}$,
\begin{align}
  \Delta_3 = \Delta_1 + \Delta_2 + 2n \qquad \Longrightarrow \qquad c_{123}' = 0\,,
\label{eq: consistency condition}
\end{align}
where\footnote{In \cite{Bobev:2025yxp}, following \cite{Bobev:2025gzu}, $c'_{ijk} = c_{ijk} + \tfrac12(m_i^2-m_j^2-m_k^2)\,d_{ijk}$, which allows for a single derivative coupling for each triple of fields. \eqref{eq: cprime} reduces to this when only one of $d_{123}$, $d_{231}$, $d_{312}$ is non-zero.} 
\begin{align}
  c'_{123} = c_{123} + \frac{m_1^2 - m_2^2 - m_3^2}{2}\,d_{123} + \frac{m_2^2 - m_3^2 - m_1^2}{2}\,d_{231} + \frac{m_3^2 - m_1^2 - m_2^2}{2}\,d_{312}\,.
\label{eq: cprime}
\end{align}
This consistency condition has been shown to place non-trivial constraints \cite{Bobev:2025yxp,Revello:2026eqp,Revello:2026opc,Revello:2026yla} on proposed scale-separated AdS string theory vacua of DGKT type \cite{Coudarchet:2023mfs,DeWolfe:2005uu,Camara:2005dc}, whose spectra are known to feature many (super-)extremal arrangements \cite{Conlon:2021cjk,Apers:2022zjx,Apers:2022tfm}; see also \cite{Arboleya:2025jko,Arboleya:2026irl,Tringas:2026ptt,Aikot:2026btp,Aggarwal:2026hkw,Menet:2026zqj}.

In contrast, the non-vanishing of the extremal coupling $c_{123}'$ has been shown to be perfectly consistent, both from a bottom-up perspective \cite{Castro:2024cmf} and in a number of top-down string and M-theory setups with half-maximal supersymmetry \cite{Chester:2025jxg,Chester:2025wti}. However, as noted in \cite{Bobev:2025yxp,Revello:2026opc,Revello:2026yla,Revello:2026eqp}, each of these works violates some of the assumptions above: the analysis of \cite{Castro:2024cmf} effectively takes the cubic couplings $c_{123},d_{123}$ to scale like $\sqrt{c}$, while the top-down scenarios of \cite{Chester:2025jxg,Chester:2025wti} feature an infinite number of fields, arising from a Kaluza--Klein reduction, as well as a second set of (non-extremal) cubic couplings which scale as $c^{1/d}$.

The purpose of this note is twofold. We will first show that the methods introduced both in \cite{Chester:2025jxg,Chester:2025wti} and in \cite{Castro:2024cmf} to make sense of extremal couplings continue to apply to the EFT \eqref{eq: EFT}; that is, neither analysis really uses its violation of the assumptions of \cite{Bobev:2025yxp}. We will secondly revisit the argument put forward in \cite{Bobev:2025yxp}, determine its flaw, and show that when corrected it in fact provides a third, independent derivation of precisely the same results as \cite{Castro:2024cmf} and \cite{Chester:2025jxg,Chester:2025wti}.

We conclude that a non-zero extremal coupling $c_{123}'\neq 0$ in the EFT \eqref{eq: EFT} is consistent with all of the basic notions of holography, including large $N$ factorisation. 

\paragraph{A note on conventions} In this paper, a CFT scalar primary $\cO$ will always be normalised such that its 2-point function satisfies $\langle \cO(x) \cO(y) \rangle = |x-y|^{-2\oDelta}$. The numerator of this 2-point function is not $1$ up to terms small at large $c$. It is exactly $1$. Meanwhile $\oDelta = \Delta + \dots $ denotes the exact scaling dimension of $\cO$ at finite $c$.

This is in contrast to the notation of several of the relevant papers on this topic. For instance, \cite{Castro:2024cmf} uses a normalisation that is more natural from the bulk perspective, in which the primary $\cO_{\text{\cite{Castro:2024cmf}}}$ is defined exactly as the operator sourced by the canonically normalised bulk field $\eta^{1/2}\phi$, and as such its 2-point function satisfies
 \begin{align}
  \langle\cO_{\text{\cite{Castro:2024cmf}}}(x)\cO_{\text{\cite{Castro:2024cmf}}}(y) \rangle = \left(\frac{(2\Delta-d)\Gamma(\Delta)}{\pi^{d/2}\Gamma(\Delta-\frac{d}{2})} + O \left(\frac{1}{c}\right) \right)\frac{1}{|x-y|^{2\oDelta}}\,.
\end{align}
Our $\cO$ is related to $\cO_{\text{\cite{Castro:2024cmf}}}$ by a rescaling by the square root of the prefactor appearing here, as well as a conventional sign. Meanwhile, \cite{Bobev:2025yxp} fix normalisations only up to their scaling with $c$: single- and double-trace operators have 2-point functions of order $c^0$, while the single-particle operators \cite{Aprile:2020uxk} dual to bulk fields carry an additional factor of $c^{-1/2}$. In particular, the 3-point coefficients $C_{ijk}=\eta^{-2}c'_{ijk}A_{\Delta_i\Delta_j\Delta_k}$ of \cite{Bobev:2025yxp} are those of single-particle operators whose 2-point function has numerator $\frac{(2\Delta-d)\Gamma(\Delta)}{\pi^{d/2}\Gamma(\Delta-\frac{d}{2})}\,\eta^{-1}$ at tree level.

\newpage 
\section{A problem, and its resolution}\label{sec: problem and resolution}

So, what's the big deal with extremal couplings? The 3-point function of three scalar operators $\cO_i$ dual to three scalar fields in the theory \eqref{eq: EFT} is fixed by conformal symmetry to take the form
\begin{align}
  \langle \cO_1(x_1) \cO_2(x_2)\cO_3(x_3)\rangle = \frac{\overline{\lambda}_{123}}{
  |x_{12}|^{\overline{\Delta}_1+\overline{\Delta}_2-\overline{\Delta}_3}
  |x_{23}|^{\overline{\Delta}_2+\overline{\Delta}_3-\overline{\Delta}_1}
  |x_{31}|^{\overline{\Delta}_3+\overline{\Delta}_1-\overline{\Delta}_2}}\,.
  \label{eq: 3pt}
\end{align}
We can equivalently regard $\overline{\lambda}_{123}$ as the exact OPE coefficient for $\cO_3$ in the OPE of $\cO_1,\cO_2$, where our normalisation is such that
\begin{align}
  \cO_1(x)\,\cO_2(0) \sim \frac{\overline{\lambda}_{123}}{|x|^{\overline{\Delta}_1+\overline{\Delta}_2-\overline{\Delta}_3}}\,\cO_3(0) + \dots\,.
\end{align}
The leading contribution then to $\overline{\lambda}_{123}$ at large $c$ comes from a cubic Witten diagram \cite{Freedman:1998tz}. In terms of the bulk coupling $c_{123}'$ defined in \eqref{eq: cprime}, one finds
\begin{align}
  \overline{\lambda}_{123} = \frac{\lambda_{123}}{c^{1/2}}  + \dots\,, 
\end{align}
where
\begin{align}
  \lambda_{123} = {}&\frac{1}{2}\sqrt{\frac{\Gamma(d+2)}{(d-1)\,\Gamma(\tfrac{d}{2})^3}}\;
  \frac{c'_{123}}{\prod_{i=1}^{3}\Gamma(\Delta_i)^{1/2}\,\Gamma\!\left(\Delta_i-\frac{d}{2}+1\right)^{1/2}}\nn\\
  &\times\Gamma\!\left(\tfrac{\Delta_1 + \Delta_2 - \Delta_3}{2}\right)
  \Gamma\!\left(\tfrac{\Delta_2 + \Delta_3 - \Delta_1}{2}\right)
  \Gamma\!\left(\tfrac{\Delta_3 + \Delta_1 - \Delta_2}{2}\right)
  \Gamma\!\left(\tfrac{\Delta_1 + \Delta_2 + \Delta_3-d}{2}\right).
  \label{eq: OPE coeff}
\end{align}
To arrive at this expression we have used the leading order relation between the bulk inverse coupling $\eta$ and the central charge $c$ \cite{Liu:1998bu,Kovtun:2008kx},
\begin{align}
  \eta \sim  \frac{(d-1)\,\Gamma(\tfrac{d}{2})^3}{8\pi^{d/2}\,\Gamma(d+2)}\, c\,.
  \label{eq: eta c}
\end{align}
This central charge $c$, often called $c_T$, in turn appears in the stress tensor 2-point function as
\begin{align}
  \langle T_{\mu\nu}(x)\, T_{\rho\sigma}(0)\rangle = \frac{\Gamma(\tfrac{d}{2})^2}{4\pi^d}\,\frac{c}{x^{2d}}\left(\frac{1}{2}\Big(I_{\mu\rho}(x)I_{\nu\sigma}(x) + I_{\mu\sigma}(x)I_{\nu\rho}(x)\Big) - \frac{1}{d}\,\delta_{\mu\nu}\delta_{\rho\sigma}\right),
\end{align}
where $I_{\mu\nu}(x) = \delta_{\mu\nu} - 2x_\mu x_\nu/x^2$ and $T_{\mu\nu}$ is canonically normalised, such that a free real scalar has $c = d/(d-1)$ \cite{Osborn:1993cr}.

In addition to the `single trace' operators $\cO_i$ we also have multi-trace operators, all of which may appear in the $\cO_1\cO_2$ OPE. A special subset of these operators is the double traces formed of one $\cO_1$ and one $\cO_2$, which are distinguished by their $O(1)$ coefficients in the OPE $\cO_1\cO_2$. These coefficients are just given by Wick contractions, i.e. generalised free field theory. Note that our normalisation is such that the lowest twist scalar double trace $\cO_1\cO_2$ has OPE coefficient $\overline{\lambda}=1+\dots$.

All of this goes wrong however when
\begin{align}
  \Delta_3 = \Delta_1 + \Delta_2\,,  
  \label{eq: extremal}
\end{align}
along with the cyclic permutations, since \eqref{eq: OPE coeff} has simple poles at these points. We also have poles at the super-extremal arrangements $\Delta_3 = \Delta_1 + \Delta_2 + 2n$, $n=1,2,\dots$, which introduce essentially no new features and can be dealt with entirely analogously.

So, what to do? The punchline is that when the bulk masses $m_1,m_2,m_3$ are such that \eqref{eq: extremal} is satisfied, \eqref{eq: OPE coeff} is simply not a useful formula. Instead, associated to the bulk field $\phi_3$ are a pair of scalar primaries $\cO_\pm$ which have $O(1)$ coefficients in the OPE $\cO_1\cO_2$ given by\footnote{Here and below we take $\phi_1$ and $\phi_2$ to be distinct fields, and $\cO_1\cO_2$ to be the only double trace degenerate with $\cO_3$ in the $c\to\infty$ limit. Otherwise the scalings with $c$ below are unchanged but the coefficients are not: for $\phi_1=\phi_2$ the double trace is normalised differently, and when several double traces are degenerate $\cO_3$ mixes at order $c^{-1/2}$ with each one to which it couples.}
\begin{align}
  \overline{\lambda}_{12\pm} = \frac{1}{\sqrt{2}} + O\!\left(\frac{1}{c^{1/2}}\right),
\label{eq: OPE coeff answer}
\end{align}
and conformal dimensions
\begin{align}
  \oDelta_\pm = \Delta_3 \pm \frac{\sigma}{c^{1/2}} +  O\!\left(\frac{1}{c}\right),
\label{eq: conf dim answer}
\end{align}
where
\begin{align}
  \sigma = -c_{123}'\,\sqrt{\frac{\Gamma(d+2)}{(d-1)\,\Gamma(\tfrac{d}{2})^3}\;
  \frac{\Gamma\!\left(\Delta_1+\Delta_2-\frac{d}{2}\right)\Gamma(\Delta_1)\Gamma(\Delta_2)}{\left(\Delta_1+\Delta_2-\frac{d}{2}\right)\Gamma(\Delta_1+\Delta_2)\Gamma\!\left(\Delta_1-\frac{d}{2}+1\right)\Gamma\!\left(\Delta_2-\frac{d}{2}+1\right)}}\,.
  \label{eq: sigma}
\end{align}
Note that $\sigma$ is precisely the residue of the pole of \eqref{eq: OPE coeff} at the extremal point, $\lambda_{123} = \sigma/(\Delta_3-\Delta_1-\Delta_2) + O(1)$ as $\Delta_3\to\Delta_1+\Delta_2$.\footnote{The signs of $\lambda_{123}$ and $\sigma$ are not physical. Both flip under $\phi_3\to-\phi_3$, which sends $\cO_3\to-\cO_3$ and $c'_{123}\to-c'_{123}$, and which also exchanges the roles of $\cO_+$ and $\cO_-$ below. The overall sign of \eqref{eq: OPE coeff} further depends on the sign convention for the coupling of boundary sources to operators; ours agrees with \cite{Bobev:2025yxp}.}

It's worth noting that from the perspective of the bulk, we can reorganise the EFT such that $\cO_+$ is the single-particle operator dual to a bulk field, while $\cO_-$ is realised as a multi-particle state. This will be demonstrated in Section \ref{sec: gap}.

How are the CFT data \eqref{eq: OPE coeff answer} and \eqref{eq: conf dim answer} consistent with the requirement that we should land on a generalised free field theory in the strict $c\to \infty$ limit? In this limit, the space of scalar primaries of dimension $\Delta_3$ is two-fold degenerate, spanned by the single trace $\cO_3$ and double trace $\cO_1 \cO_2$. As we will see, in the $c\to \infty$ limit our operators $\cO_\pm$ land on a particular orthonormal basis for this operator subspace,
\begin{align}
  \cO_\pm \to \frac{1}{\sqrt{2}}\big(\cO_1 \cO_2 \pm \cO_3\big)\,.
\end{align}
The factor of $\frac{1}{\sqrt{2}}$, necessary for our unit normalisation of operators, trickles down to the corresponding factor in \eqref{eq: OPE coeff answer}.

\section{Two independent derivations}

This section is concerned with deriving the results \eqref{eq: OPE coeff answer} and \eqref{eq: conf dim answer}, first using the approach of \cite{Chester:2025jxg,Chester:2025wti}, and then again using the approach of \cite{Castro:2024cmf}. In particular, each derivation is independent and complete by itself, up to the overall sign of the anomalous dimension that the approach of \cite{Chester:2025jxg,Chester:2025wti} does not fix, but that of \cite{Castro:2024cmf} does.

\subsection{Compute something finite, instead}\label{subsec: 4pt}

When faced with a computation that goes wrong---namely, the attempt to extract CFT data from a 3-point Witten diagram when the vertex becomes extremal---it is natural to ask: is there a different, well-defined computation I can do instead that will give me the information I want?

In this case, the answer is yes. It has long been appreciated that a Witten diagram that features an extremal vertex only diverges if the `heavy' (i.e. $\phi_3$) leg of that vertex reaches the AdS boundary \cite{DHoker:1999jke,Chester:2025wti}. If on the other hand all such heavy legs are internal, then everything is finite.

Let us then consider the 4-point function
\begin{align}
  \langle \cO_1(x_1)\cO_2(x_2)\cO_1(x_3)\cO_2(x_4) \rangle = \frac{G(U,V)}{x_{12}^{\oDelta_1 + \oDelta_2}x_{34}^{\oDelta_1 + \oDelta_2}x_{13}^{\oDelta_1 - \oDelta_2}x_{24}^{\oDelta_2 - \oDelta_1}}\,,
  \label{eq: 4pt}
\end{align}
where we define cross-ratios
\begin{align}
  U = \frac{x_{12}^2 x_{34}^2}{x_{13}^2 x_{24}^2},\qquad V = \frac{x_{14}^2 x_{23}^2}{x_{13}^2 x_{24}^2}\,.
\end{align}
The point then is that there are Witten diagram contributions to this 4-point function involving the exchange of $\phi_3$ with two extremal vertices, and yet each such contribution is completely finite. It was explained in \cite{Chester:2025jxg,Chester:2025wti} how to use this fact to decipher the correct replacement of the formula \eqref{eq: OPE coeff} relevant for extremal couplings. Let us now re-run this calculation in the simplified setting of \eqref{eq: EFT} (and in particular, in a theory with a finite number of fields).

Before proceeding, it is worth noting that some of the following calculations, while conceptually straightforward, are nonetheless a bit computationally cumbersome. Aficionados will know that this is just an artefact of working in position space, and that working in Mellin space \cite{Mack:2009mi,Penedones:2010ue,Fitzpatrick:2011ia,Rastelli:2017udc} makes things rather simpler. We comment further on this below, but for now plough on in position space, in the interest of introducing the absolute minimum in technology beyond CFT basics. 

The $s$-channel conformal block decomposition reads
\begin{align}
  G(U,V) = \sum_{\cO} \overline{\lambda}_{\cO}^2 \,g_{\oDelta,\ell}(U,V)\,,
  \label{eq: conf block decomp}
\end{align}
where here $\overline{\lambda}_\cO = \overline{\lambda}_{12\cO}$ is the exact coefficient of $\cO$ in the OPE $\cO_1\cO_2$, and $(\oDelta,\ell)$ are the dimension and spin of $\cO$. The conformal blocks \cite{Dolan:2000ut} are $g_{\oDelta,\ell}(U,V)=g^{\oDelta_{12},\oDelta_{12}}_{\oDelta,\ell}(U,V)$ where the external dimensions are $\oDelta_{12} = \oDelta_1 - \oDelta_2$. We normalise them such that 
\begin{align}
  g^{\oDelta_{12},\oDelta_{12}}_{\oDelta,\ell}(U,V)\sim z^{(\oDelta-\ell)/2}\bar{z}^{(\oDelta+\ell)/2},\qquad z\ll\bar{z}\ll 1\,,
\end{align}
where $U = z\bar{z}$, $V = (1-z)(1-\bar{z})$. In particular this normalisation is consistent with \eqref{eq: 3pt}.

We first consider the scenario of generic bulk masses $\{m_i\}$. In the $c\to \infty$ limit, the CFT data is given by that of a generalised free field theory (GFFT), in which all correlation functions are given by Wick contractions. In particular, in GFFT the only operators with non-zero OPE coefficients $\olambda_\cO\neq 0$ are `double traces': composite operators that schematically take the form\footnote{It is a non-trivial fact that $(n,\ell)$ uniquely parameterise the conformal primaries we can build from one $\cO_1$ and one $\cO_2$. The exact form of these operators at generic $(n,\ell)$ is given by  a complicated sum of terms in which the derivatives in \eqref{eq: DTs} hit different operators \cite{Mikhailov:2002bp,Penedones:2010ue}; or equivalently by the `conglomeration' of $\cO_1$ and $\cO_2$ \cite{Fitzpatrick:2011dm}.}
\begin{align}
  [\cO_1\cO_2]_{n,\ell}\sim\,\,:\!\cO_1 \square^n \partial^\ell \cO_2 \!:\,, 
  \label{eq: DTs}
\end{align}
with conformal dimension $\oDelta = \Delta_1 + \Delta_2 + 2n+\ell$. In particular $[\cO_1\cO_2]_{0,0}$ has OPE coefficient $\olambda_{\cO_1\cO_2} = 1$ in our conformal block conventions.

Now we go to large but finite $c$, still taking generic masses $\{m_i\}$. All single and higher trace operators now have CFT data given by a $1/c$ expansion; the form and indeed the coefficients of these expansions are dictated in the bulk by Witten diagrams \cite{Heemskerk:2009pn,Fitzpatrick:2011dm}.

First consider the contribution of single trace $\cO_3$ dual to the bulk field $\phi_3$ to the conformal block expansion \eqref{eq: conf block decomp}. The CFT data of $\cO_3$ take the form
\begin{align}
  \oDelta_3 	&= \Delta_3 + O\left(\frac{1}{c}\right),		\nn\\
  \olambda_3	&= \frac{1}{c^{1/2}}\left(\lambda_3 + O\left(\frac{1}{c}\right)\right).
\end{align}
 We can then expand both the squared OPE coefficient and the internal dimension\footnote{There is a small subtlety here, which is that the conformal blocks also depend on $c$ via the difference of external dimensions $\oDelta_{12} = \Delta_1 - \Delta_2 + O(1/c)$. This issue did not arise in \cite{Chester:2025wti,Chester:2025jxg} since the dimensions of all external operators were protected by supersymmetry there. The additional terms in the $1/c$ expansion one finds by expanding these external dimensions, as well as the external dimensions appearing in the denominator of \eqref{eq: 4pt}, are accounted for precisely by Witten diagrams featuring self-energy loops on external legs; the details of how this works out are standard and thus omitted.} of the conformal block to write
\begin{align}
  \olambda_3^2 g_{\oDelta_3,0}(U,V) = \frac{1}{c}\lambda_3^2 g_{\Delta_3,0}(U,V) + \dots\,. 
\end{align}
Each cubic Witten diagram vertex comes with a factor of $c^{-1/2}$. Precisely one Witten diagram contributes to $\lambda_3^2$, which is the $s$-channel exchange diagram with $\phi_3$ on its internal leg \cite{Hijano:2015zsa}. Computing this contribution, one recovers precisely $\lambda_3^2 = \lambda_{123}^2$ where $\lambda_{123}$ was given in \eqref{eq: OPE coeff}.

Note then that $\lambda_3^2$ has a double pole in the extremal limit $\Delta_3\to \Delta_1 + \Delta_2$. Yet, the complete 4-point function is finite in this limit. So some other contribution to the conformal block expansion \eqref{eq: conf block decomp} must diverge and cancel with this pole.

To find it, we consider the contribution from the double trace $\cO_\DT\equiv[\cO_1\cO_2]_{0,0}$, which corresponds to a double particle state of bulk fields $\phi_1$ and $\phi_2$. Its CFT data take the form
\begin{align}
  \oDelta_\DT 	&= \Delta_1 + \Delta_2 + \frac{\gamma}{c} + O\left(\frac{1}{c^2}\right),	\nn\\
  \olambda_\DT	&= \lambda_\DT^{(0)} + \frac{1}{c}\lambda_\DT^{(1)} + O\left(\frac{1}{c^2}\right).
\end{align}
Again expanding the OPE coefficient and internal dimension at large $c$ we have
\begin{align}
  \olambda_\DT^2 g_{\oDelta_\DT,0}(U,V) = \bigg[ &(\lambda_\DT^{(0)})^2g_{\Delta,0}(U,V) \nn\\
  &+ \frac{1}{c}\left((\lambda_\DT^{(0)})^2 \gamma \,\partial_\Delta + 2 \lambda_\DT^{(0)}\lambda_\DT^{(1)}\right)g_{\Delta,0}(U,V) + \dots  \bigg]_{\Delta=\Delta_1+\Delta_2}\,.
\label{eq: DT expn}
\end{align}
The $O(1)$ term comes from GFFT, i.e. the single disconnected Witten diagram; computing this diagram is a reassuring albeit long-winded way to retrieve the known $(\lambda_\DT^{(0)})^2=1$.

Meanwhile, the coefficients $(\lambda_\DT^{(0)})^2 \gamma $ and $2\lambda_\DT^{(0)}\lambda_\DT^{(1)}$ appearing in the order $c^{-1}$ term each receive contributions from all exchange diagrams, contact diagrams, and in the case of the former, disconnected 1-loop diagrams. Our interest is in the contributions that are singular in the extremal limit $\Delta_3\to \Delta_1 + \Delta_2$, which come solely from $s$-channel exchange of $\phi_3$. We find
\begin{align}
  (\lambda_\DT^{(0)})^2 \gamma &= \frac{(2\Delta_1+2\Delta_2-d)\,\sigma^2}{(\Delta_1+\Delta_2-\Delta_3)(\Delta_1+\Delta_2+\Delta_3-d)} + (\text{regular})\,,\nn\\
2\lambda_\DT^{(0)}\lambda_\DT^{(1)} &= \frac{(2\Delta_1+2\Delta_2-d)\,\sigma^2 H}{(\Delta_1+\Delta_2-\Delta_3)(\Delta_1+\Delta_2+\Delta_3-d)}	\nn\\
&\qquad - \frac{(2\Delta_1+2\Delta_2-d)^2\,\sigma^2}{(\Delta_1+\Delta_2-\Delta_3)^2(\Delta_1+\Delta_2+\Delta_3-d)^2} + (\text{regular})\,,
\label{eq: DT singular}
\end{align}
where $H = \gamma_E + \psi(\Delta_1) + \psi(\Delta_2) - \psi(\Delta_1+\Delta_2)$, with $\psi$ the digamma function and $\gamma_E$ the Euler--Mascheroni constant. Meanwhile $\sigma$ was defined in \eqref{eq: sigma}. 

So we've found our other poles, which must cancel the divergences of the $\cO_3$ contribution to the expansion \eqref{eq: conf block decomp}. Indeed they do, and we find that in the limit $\Delta_3\to \Delta_1 + \Delta_2$ we have
\begin{align}
  &\olambda_3^2 g_{\oDelta_3,0}(U,V)+\olambda_\DT^2 g_{\oDelta_\DT,0}(U,V)\nn\\
  & \to  \bigg[ g_{\Delta,0}(U,V) + \frac{1}{c}\left(\frac{1}{2}\sigma^2 \,\partial_\Delta^2 + \text{lower derivatives}\right)g_{\Delta,0}(U,V) + \dots  \bigg]_{\Delta=\Delta_1+\Delta_2=\Delta_3}\,.
  \label{eq: expn with sigma}
\end{align}
Those familiar with Mellin space will understand what has happened: away from extremality we have a double pole in $s$ at the double trace, giving a $\log U$ at small $U$ and thus the single $\partial_\Delta$ in \eqref{eq: DT expn}, while we have a single pole in $s$ at the single trace. At extremality these poles collide. This triple pole in $s$ gives us a $\log^2 U$ at small $U$, and thus the double derivative $\partial_\Delta^2$ appearing in \eqref{eq: expn with sigma}. Those unfamiliar with Mellin space can pretend they didn't read this paragraph.

We are left then to interpret \eqref{eq: expn with sigma} in terms of CFT data. At extremality, $\Delta_3 = \Delta_1 + \Delta_2$, the operator subspace in GFFT of scalar primaries of dimension $\Delta_3$ is two-fold degenerate. This degeneracy is generically lifted at finite $c$, as for the degenerate double-trace operators studied in \cite{Alday:2017xua,Aprile:2017bgs,Aprile:2017xsp}. We can nonetheless still define\footnote{For this to be concrete we need to fix the normalisation of $\cO_3$ and $\cO_\DT$, since neither is generically a primary operator, and thus our usual normalisation convention does not apply. We define $\cO_3$ as the operator sourced by the canonically normalised field $\eta^{1/2}\phi_3$, up to a constant (i.e. $c$-independent) normalisation such that $\langle \cO_3 \cO_3\rangle = (1+\dots)/|x-y|^{2\Delta_3}$. We define $\cO_\DT = \,:\!\cO_1 \cO_2\!:$ where $\cO_{1,2}$ are primaries normalised in the usual way.} CFT operators $\cO_3$ and $\cO_\DT$ at finite $c$, dual to the relevant single and double particle states in the bulk, using sources as normal. They're just not generically still eigenoperators of dilatations at finite $c$. Instead, they are related to the true scalar primaries $\cO_\pm$ by some non-degenerate matrix $R$, such that
\begin{align}
  \begin{pmatrix}
  	\cO_3 \\ \cO_\DT
  \end{pmatrix} = R \begin{pmatrix}
  	\cO_+ \\ \cO_-
  \end{pmatrix}. 
\end{align}
Taking the polar decomposition of $R$, we deduce that conformal symmetry constrains the 2-point functions of the mixed operators as
\begin{align}
  \begin{pmatrix}
  	\langle \cO_3(x) \cO_3(y)\rangle 		&  \langle \cO_3(x) \cO_\DT(y) \rangle \\
  	 \langle \cO_\DT(x) \cO_3(y) \rangle 	&  \langle \cO_\DT(x) \cO_\DT(y) \rangle 
  \end{pmatrix} = \frac{1}{|x-y|^{2\Delta_3}}S\exp\left(-M \log|x-y|^2 \right)S\,,
\label{eq: mixing matrix intro}
\end{align}
where $M$ and $S$ are real symmetric $2\times 2$ matrices, with $S$ positive definite. The unmixed spectrum is determined then by orthogonally diagonalising $M$; if $P^TMP$ is diagonal with $P$ orthogonal then $R=SP$.

In particular, the eigenvalues $\gamma_\pm$ of $M$ give us the scaling dimensions $\oDelta_\pm = \Delta_3 +\gamma_\pm$ of the unmixed spectrum.

Witten diagram power counting then tells us that both $M$ and $S$ can be expanded in a series in $c^{-1/2}$, with even terms diagonal and odd terms vanishing on the diagonal. The leading behaviour of each is
\begin{align}
  M &= \frac{1}{c^{1/2}}M^{(0)} + O\left(\frac{1}{c}\right),		\nn\\
  S &= \mathds{1}_2 + O\left(\frac{1}{c^{1/2}}\right),
\end{align}
where $M^{(0)}$ is determined by its off-diagonal component, whose non-zero value we will shortly compute. But just that it is non-zero tells us that the unmixed operators take the form
\begin{align}
  \cO_\pm = \frac{1}{\sqrt{2}}(\cO_\DT \pm \cO_3) + \dots\,,
  \label{eq: O pm def}
\end{align}
where the ellipsis denotes further corrections, suppressed at large $c$. The leading OPE coefficients of $\cO_\pm$ can be read off from GFFT, as
\begin{align}
  \olambda_\pm = \frac{1}{\sqrt{2}}  + O\left(\frac{1}{c^{1/2}}\right).
\end{align}
To get the leading anomalous dimensions of these unmixed operators we need the eigenvalues of $M^{(0)}$, i.e. its off-diagonal element $M^{(0)}_{12}$. To find this, we can consider the contribution to the conformal block expansion \eqref{eq: conf block decomp} from these unmixed operators, which at large $c$ can be expanded as
\begin{align}
  &\overline{\lambda}_{\cO_+}^2 \,g_{\oDelta_+,0}(U,V) + \overline{\lambda}_{\cO_-}^2 \,g_{\oDelta_-,0}(U,V) \nn\\
  &\quad =\bigg[ (v \cdot v)g_{\Delta,0}(U,V) \nn\\
   &\hspace{15mm}+ \frac{1}{c^{1/2}}(v \cdot M^{(0)}v) \,\partial_\Delta g_{\Delta,0}(U,V) \nn\\
  &\hspace{15mm}+ \frac{1}{c}\left(\frac{1}{2}(v \cdot (M^{(0)})^2v) \,\partial_\Delta^2 + \text{lower derivatives}\right)g_{\Delta,0}(U,V) + \dots  \bigg]_{\Delta=\Delta_3}\,,
\end{align}
where here $v=(0,1)$ are the GFFT OPE coefficients of the basis $(\cO_3,\cO_\DT)$ of the degenerate operator subspace. To arrive at this formula, we have first expanded the unmixed CFT data in a large $c$ expansion, before changing basis to the mixed basis $(\cO_3,\cO_\DT)$.
The term\footnote{One would also generically expect a term at order $c^{-1/2}$ with no $\partial_\Delta$. Its vanishing tells us that the unmixed OPE coefficients take the form $\olambda_\pm = \frac{1}{\sqrt{2}}  \pm \frac{a}{c^{1/2}} + O\left(\frac{1}{c}\right)$ for some $a$. But indeed this can be independently deduced by the slightly formal observation that the large $c$ expansion is invariant under a combined sign flip of $c^{1/2}\to -c^{1/2}$ and $\cO_i\to -\cO_i$, which sends $\cO_\pm \to \cO_\mp$.} at order $c^{-1/2}$ must of course vanish, since the Witten diagram expansion starts at order $c^{-1}$, and indeed it does simply by $M_{22}^{(0)}=0$.

By comparison with \eqref{eq: expn with sigma}, we establish
\begin{align}
  M^{(0)} = \alpha \begin{pmatrix}
  	0 & \sigma \\
  	\sigma & 0
  \end{pmatrix},\qquad \alpha\in \{\pm 1\}\,.
\end{align}
Then, the unmixed operators $\cO_\pm$ have dimensions
\begin{align}
  \oDelta_\pm = \Delta_3 \pm \frac{\alpha \sigma}{c^{1/2}} + O\left(\frac{1}{c}\right).
\end{align}
We learn that the unmixed spectrum is made up of two operators, both with OPE coefficients $\olambda = \frac{1}{\sqrt{2}} + O(c^{-1/2})$, and with scaling dimensions $\oDelta = \Delta_3 \pm \sigma c^{-1/2} + O(1/c)$. Which one is $\cO_+$ and which is $\cO_-$, so defined in \eqref{eq: O pm def}, is determined by $\alpha\in \{\pm 1\}$ which in fact cannot be deduced from this 4-point function. We will be able to fix this sign, however, in Section \ref{subsec: 3pt}.

\subsection{Compute something infinite, carefully}\label{subsec: 3pt}

The virtue of the calculation of Section \ref{subsec: 4pt} is that it is concrete: we have dealt with the issue of the diverging 3-point Witten diagram by doing a computation that is manifestly finite, whose interpretation is unambiguous given the basic rules of CFT along with consistency with generalised free fields in the $c\to\infty$ limit.

Our entire goal was to compute a single number, the off-diagonal element $M_{12}^{(0)}$ of the leading mixing matrix $M^{(0)}$. And we only succeeded in doing so up to a sign. Is there another way to compute this number without invoking the machinery of 4-point functions and their conformal block expansions? And if so, can we fix this pesky sign $\alpha$?

Yes, and also yes. The point is to just make sense of the naively divergent 3-point Witten diagram directly, using holographic renormalisation \cite{deHaro:2000vlm,Bianchi:2001kw,Skenderis:2002wp}.

Let us denote by $S^{(0)}$ the leading correction to $S$, i.e. $S = \mathds{1}_2 + c^{-1/2}S^{(0)}+\dots$. In particular $S^{(0)}$ is symmetric with vanishing diagonal elements. We then have
\begin{align}
  \langle \cO_3(x) \cO_\DT(y) \rangle = \frac{1}{c^{1/2}} \frac{2S^{(0)}_{12}-M^{(0)}_{12}\log|x-y|^2}{|x-y|^{2\Delta_3}} + O\left(\frac{1}{c}\right).
\label{eq: 2pt target}
\end{align}
The idea then is to just compute this directly from the bulk. The starting point is the 3-point function of $\cO_{1,2,3}$, which of course naively diverges. The key result of \cite{Castro:2024cmf} is to regularise this divergence, which in our conventions leads to the result
\begin{align}
  \langle \cO_3(x) \cO_1(y) \cO_2(z) \rangle &= \frac{\sigma}{2c^{1/2}}\,\frac{1}{|x-y|^{2\Delta_1}|x-z|^{2\Delta_2}}\,\log\frac{|y-z|^2}{|x-y|^2|x-z|^2}		\nn\\
  &\qquad + \frac{\mu}{c^{1/2}}\,\frac{1}{|x-y|^{2\Delta_1}|x-z|^{2\Delta_2}}	+ O\left(\frac{1}{c}\right),
\end{align}
where as ever $\sigma$ is given in \eqref{eq: sigma}. Meanwhile, the constant $\mu$ is given up to normalisation by the coefficient of a particular finite counterterm, the details of which are given in \cite{Castro:2024cmf}. The length scale that makes the argument of the logarithm dimensionless has been absorbed into $\mu$, which shifts by a multiple of $\sigma$ when that scale is changed.

 We can then seek the desired 2-point function \eqref{eq: 2pt target} by taking $z\to y$, which itself takes some care to regulate, as explained in \cite{Castro:2024cmf}. After conversion to our conventions, we find
\begin{align}
  \langle \cO_3(x) \cO_\DT(y) \rangle = \frac{1}{c^{1/2}} \frac{\mu-\sigma\log|x-y|^2}{|x-y|^{2\Delta_3}} + O\left(\frac{1}{c}\right).
\end{align}
We thus identify
\begin{align}
  M^{(0)} = \begin{pmatrix}
  	0 & \sigma \\
  	\sigma & 0
  \end{pmatrix},
\end{align}
thus fixing $\alpha = +1$. This fixes the leading OPE coefficient and anomalous dimension of $\cO_\pm$ completely, as in \eqref{eq: OPE coeff answer} and \eqref{eq: conf dim answer}.

We also find $S^{(0)}_{12}=\mu/2$, and see that the leading correction $S^{(0)}$ depends on our choice of holographic renormalisation scheme. But there is no concern here, since $\mu$ has not entered into any of the physical CFT data to the orders we have computed in \eqref{eq: OPE coeff answer} and \eqref{eq: conf dim answer}, and indeed necessarily cannot appear at any order.

\section{The no-go argument, and a third derivation}\label{sec: gap}

We have resolved the issue of an extremal coupling now twice: first using the conformal block expansion of a 4-point function, and secondly using the holographic renormalisation of the naively divergent 3-point function. There is a third independent way, which uses the self-consistency of the bulk EFT. For this, we follow closely \cite{Bobev:2025yxp}.

The first observation once again is that at extremality, the GFFT spectrum has a two-fold degeneracy at dimension $\Delta = \Delta_3 = \Delta_1 + \Delta_2$ which will generically be lifted at finite $c$. The unmixed scalar primaries will be some mixture of the single trace $\cO_3$ and double trace $\cO_\DT =\,:\!\cO_1\cO_2\!:$, so defined above. As we've already seen, this fixes the 2-point functions of the mixed operators to the form
\begin{align}
  \begin{pmatrix}
  	\langle \cO_3(x) \cO_3(y)\rangle 		&  \langle \cO_3(x) \cO_\DT(y) \rangle \\
  	 \langle \cO_\DT(x) \cO_3(y) \rangle 	&  \langle \cO_\DT(x) \cO_\DT(y) \rangle 
  \end{pmatrix} = \frac{1}{|x-y|^{2\Delta_3}}S\exp\left(-M \log|x-y|^2 \right)S\,.
\end{align}
The symmetric matrix $M$ approaches zero at large $c$, and its eigenvalues give the anomalous dimensions of the unmixed scalar primaries. The question then is what the leading contribution to $M$ is. Witten diagrammatics are enough to tell us that the first corrections on the diagonal of $M$ are possible at order $c^{-1}$. But what about the off-diagonal? Again, power counting tells us that the off-diagonal element of $M$ has an expansion in odd powers of $c^{-1/2}$, with the largest possible leading scaling $c^{-1/2}$. But computing this coefficient from the bulk requires taking a coincident point limit of the 3-point function $\langle \cO_3 \cO_1 \cO_2\rangle$, and this is precisely the object which naively diverges. Of course we know how to regulate it, but let's pretend that we don't and see how far we get. Indeed, let us be maximally ignorant and just take
\begin{align}
  M_{12} \sim \frac{1}{c^{1+\beta}}\,,
\end{align}
and try to bootstrap $\beta$. There are two distinct cases to deal with:
\begin{itemize}
  \item \textbf{Case A:} $\beta\ge 0$. In this case, the unmixed operators and corresponding scaling dimensions take the form\footnote{Strictly, the admixture of $\cO_\DT$ in $\widetilde{\cO}_3$ also receives a contribution $-c^{-1/2}S^{(0)}_{12}$ from the matrix $S$ in \eqref{eq: mixing matrix intro}, which dominates the contribution $Bc^{-\beta}$ from $M$ when $\beta>1/2$. This does not affect the argument below, which uses only that the admixture is of order one for $\beta=0$, and vanishes at large $c$ for $\beta>0$.}
\begin{align}
  &\widetilde{\cO}_3= \frac{1}{\sqrt{1+B^2c^{-2\beta}}}\left(\cO_3 + \frac{B}{c^\beta} \cO_\DT\right) + \dots  &&\text{with }\,\,\oDelta = \Delta_3 + \frac{\gamma}{c} + \dots\,, \label{eq: Case A unmixed O3}\\
  &\widetilde{\cO}_\DT= \frac{1}{\sqrt{1+B^2c^{-2\beta}}}\left(\cO_\DT - \frac{B}{c^\beta} \cO_3\right) + \dots  &&\text{with }\,\,\oDelta = \Delta_3 + \frac{\gamma'}{c} + \dots\,.
\end{align}

\item \textbf{Case B:} $\beta< 0$. Now the leading mixing effect comes from the off-diagonal, and the unmixing problem is qualitatively different. The unmixed operators now take the form
\begin{align}
\cO_\pm =\frac{1}{\sqrt{2}}\left(\cO_\DT \pm \cO_3\right) + \dots \qquad \text{with }\,\,\oDelta_\pm  = \Delta_3 \pm \frac{\gamma}{c^{1+\beta}} + \dots\,. 
\label{eq: Case B operators}
\end{align}

\end{itemize}
Now, in \cite{Bobev:2025yxp} it is assumed that the leading anomalous dimension of the unmixed operators scales like $1/c$. This means that it is implicitly assumed that we are in Case A, with our $\beta$ identified with their $\beta$. So we address this case first.

\subsection*{Case A}

It was shown in \cite{Bobev:2025yxp} that Case A is internally inconsistent. Let us re-run this argument in our conventions, for completeness.

Let us consider the scaling at large $c$ of the 3-point function $\langle \cO_1 \cO_2 \widetilde{\cO}_3 \rangle $. Witten diagrammatics give us
\begin{align}
  \langle \cO_1(x) \cO_2(y) \widetilde{\cO}_3(z)\rangle &= \frac{1}{\sqrt{1+B^2c^{-2\beta}}} \Big(\langle \cO_1(x) \cO_2(y) \cO_3(z)\rangle \nn\\
  &\qquad\qquad + \frac{B}{c^\beta}\langle \cO_1(x) \cO_2(y) \cO_\DT(z)\rangle \Big)+\dots 		\nn\\
  &=  \frac{1}{\sqrt{1+B^2c^{-2\beta}}}\left(\frac{A}{c^{1/2}} + \frac{B}{c^\beta}\right)\frac{1}{|x-z|^{2\Delta_1}|y-z|^{2\Delta_2}} + \dots\,,
  \label{eq: 3pt scaling from GFFT}
\end{align}
for some $O(1)$ constant $A$.

The key step then made in \cite{Bobev:2025yxp} is to compute this scaling again, using the basic tenets of EFT. Namely, we should be able to absorb the leading anomalous dimension $\gamma/c$ of $\widetilde{\cO}_3$ into the mass of the bulk field $\phi_3$---equivalently, into the bulk $\phi_3$ propagator---and then use this as the basis of our Witten diagram expansion. So we consider the bulk action \eqref{eq: EFT} but where we now replace
\begin{align}
  m_3^2 \to (m_3^\text{shifted})^2= \left(\Delta_3 + \frac{\gamma}{c}\right)\left(\Delta_3 + \frac{\gamma}{c}-d\right).
\end{align}
Now $\widetilde{\cO}_3$ is the operator dual to $\phi_3$. We can then consider the 3-point function $\langle \cO_1 \cO_2 \widetilde{\cO}_3\rangle$ which is non-extremal and thus perfectly finite so long as $\gamma\neq 0$. Naively, we can use \eqref{eq: OPE coeff} and expand at large $c$ to find the leading behaviour
\begin{align}
  \langle \cO_1 \cO_2 \widetilde{\cO}_3\rangle \stackrel{?}{\sim}c^{1/2}\,.
  \label{eq: 3pt scaling from EFT wrong}
\end{align}
But this isn't quite right. A key observation then is that absorbing a $c^{-1}$ correction into the mass $m_3$ screws up our power counting, and in doing so makes the normalisation of our CFT primaries relative to their dual fields more subtle. Recall, our operator conventions are such that all scalar primaries have 2-point functions $|x-y|^{-2\oDelta}$ exactly at finite $c$. In particular, there is a 1-loop `correction' to the tree-level $\phi_3$ propagator that in fact dominates tree-level.
We compute the leading large $c$ behaviour of this 1-loop diagram in Appendix \ref{app: loop}, both by a slick unitarity cut argument, and then again directly. We find
\begin{align}
  \WittenLoop = c\left(\frac{\sigma}{\gamma}\right)^2\; \WittenTree + \dots\,, 
\label{eq: loop}
\end{align}
where $\sigma$ was defined in \eqref{eq: sigma}. Once we normalise $\widetilde{\cO}_3$ correctly, we thus find
\begin{align}
  \langle \cO_1(x) \cO_2(y) \widetilde{\cO}_3(z)\rangle &= \frac{u}{\sqrt{1+u^2}}\,\frac{1}{|x-z|^{2\Delta_1}|y-z|^{2\Delta_2}} + \dots, \qquad u\equiv\frac{\sigma}{\gamma}\,c^{1/2} \nn\\
  &= \left(\pm 1 + O\left(\frac{1}{c}\right)\right)\frac{1}{|x-z|^{2\Delta_1}|y-z|^{2\Delta_2}} + \dots\,.
  \label{eq: 3pt scaling from EFT}
\end{align}
The only hope we have to match \eqref{eq: 3pt scaling from EFT} with \eqref{eq: 3pt scaling from GFFT} is if $\beta=0$. But even then, the coefficient of the $O(1)$ term is
\begin{align}
  \left|\frac{B}{\sqrt{1+B^2}}\right| <1\,,
\label{eq: coefficient bound}
\end{align}
and so the match is impossible.

We thus have a contradiction. This was used in \cite{Bobev:2025yxp} to deduce that $c_{123}'=0$. But we see that in fact all it tells us is that Case A is forbidden, and that we are forced into Case B.

Let us emphasise that the above argument is precisely equivalent to that of \cite{Bobev:2025yxp}, once brought to their conventions. This is slightly non-trivial to see. Their argument requires $A/c^{1/2}+B/c^\beta$ to scale like $c^{1/2}$, which across all of $\beta\in \R$ is solved uniquely by $\beta=-\frac{1}{2}$ (which is not an allowed value, hence the contradiction). In our normalisation the comparison is instead between $(A/c^{1/2}+B/c^\beta)/\sqrt{1+B^2c^{-2\beta}}$ and $\pm1$. The question of scaling is now qualitatively different: we get the right large $c$ scaling for all $\beta\le 0$. Of course, of these only $\beta=0$ is allowed, and it is then ruled out by the bound \eqref{eq: coefficient bound}. All of this additional subtlety is just a pesky artefact of the normalisation factor $\sqrt{1+B^2c^{-2\beta}}$.

Before moving on, it's worth noting that we could have instead tried to realise $\widetilde{\cO}_\DT$ as the operator dual to $\phi_3$ by absorbing $\gamma'/c$ rather than $\gamma/c$ into its mass, which is of course the same calculation in the bulk; what changes is the 3-point function we're trying to recover. This would not have rescued Case A: both operators overlap with $\cO_3$, so each is a pole of the $\phi_3$ propagator, and a reorganisation around either describes the same theory and has to work. But it is instructive to see how this one fails. At leading order this 3-point function is now no obstacle: as shown in \eqref{eq: 3pt scaling from EFT}, the operator dual to $\phi_3$ has 3-point coefficient $\pm1$, so it is mostly double trace, and for $\beta>0$ so is $\widetilde{\cO}_\DT$. The obstruction lies instead with $\widetilde{\cO}_3$, which this reorganisation must realise as a multi-particle state. As at the end of Case B below, exchange of $\phi_3$ shifts the dimension of that state by the pole term of \eqref{eq: DT singular}, now evaluated a distance $\gamma'/c$ from the pole, giving $-\sigma^2/(c\cdot\gamma'/c)=-\sigma^2/\gamma'$. This is of order one, so $\widetilde{\cO}_3$ cannot have dimension $\Delta_3+\gamma/c$. More generally, absorbing a shift $\delta$ into the mass of $\phi_3$ moves the multi-particle state by $-\sigma^2/(c\,\delta)$, so the two operators can sit at the same order in $1/c$ only if $\delta$ is of order $c^{-1/2}$, as in Case B.

\subsection*{Case B}

We follow the same steps. Firstly, using the explicit form \eqref{eq: Case B operators} for $\cO_+$ we have immediately from GFFT,
\begin{align}
\langle \cO_1(x) \cO_2(y) \cO_+(z) \rangle = \frac{1}{\sqrt{2}}\,\frac{1}{|x-z|^{2\Delta_1}|y-z|^{2\Delta_2}} + \dots\,.
\label{eq: find the sqrt}
\end{align}
Now we again try to match this from an EFT approach. We absorb the leading anomalous dimension into the $\phi_3$ propagator of our bulk EFT, replacing the mass of $\phi_3$ as
\begin{align}
  m_3^2 \to (m_3^\text{shifted})^2= \left(\Delta_3 + \frac{\gamma}{c^{1+\beta}}\right)\left(\Delta_3 + \frac{\gamma}{c^{1+\beta}}-d\right),
\label{eq: def mass}
\end{align}
where now the operator dual to $\phi_3$ is $\cO_+$.\footnote{This is a choice. Shifting instead by $-\gamma/c^{1+\beta}$, the operator dual to $\phi_3$ is $-\cO_-$, whose 3-point coefficient is $-1/\sqrt2$, and the argument below again gives $\gamma=\sigma$, now with $\cO_+$ realised as the multi-particle state. Indeed, at extremality the full $\phi_3$ propagator has poles at both $\oDelta_+$ and $\oDelta_-$, each with residue $\tfrac12$, and either may be absorbed into the mass of $\phi_3$.} Once again we have to be careful about normalisation of the operator $\cO_+$, as the $\phi_3$ propagator receives the following loop contribution,
\begin{align}
  \WittenLoop = c^{2\beta+1}\left(\frac{\sigma}{\gamma}\right)^2 \; \WittenTree + \dots\,. 
\label{eq: loop again}
\end{align}
Taking this into account, and using \eqref{eq: OPE coeff}, we find at large $c$,
\begin{align}
\langle \cO_1(x) \cO_2(y) \cO_+(z) \rangle =\frac{\sigma}{\gamma}\frac{c^{\beta+1/2}}{\sqrt{1+ c^{2\beta+1}(\sigma/\gamma)^2}}\,\frac{1}{|x-z|^{2\Delta_1}|y-z|^{2\Delta_2}} + \dots\,. 
\label{eq: correct EFT 3pt}
\end{align}
To match \eqref{eq: find the sqrt} we need precisely $\beta=-\tfrac12$: for $\beta<-\tfrac12$ the coefficient in \eqref{eq: correct EFT 3pt} vanishes as $c\to\infty$, while for $-\tfrac12<\beta<0$ it tends to $\pm1$ rather than $1/\sqrt2$.
We can furthermore match the coefficients, to find
\begin{align}
  \frac{\sigma}{\gamma}\frac{1}{\sqrt{1+ (\sigma/\gamma)^2}} = \frac{1}{\sqrt{2}} \quad \Longrightarrow \quad \gamma = \sigma\,.
\end{align}
We thus find precisely the same leading anomalous dimension for $\cO_+$ as we did by two other methods in Sections \ref{subsec: 4pt} and \ref{subsec: 3pt}.

Finally, a bit of bookkeeping: what has become of $\cO_-$? In our reorganisation of the bulk EFT with shifted mass \eqref{eq: def mass} it lives on, as it must, as a multi-particle state. One way to see it in the spectrum is to again consider the 4-point function $\langle \cO_1 \cO_2 \cO_1 \cO_2 \rangle$. In the EFT, $s$-channel exchange of $\phi_3$ produces the conformal block of $\cO_+$, together with corrections to the CFT data of the double trace $[\cO_1\cO_2]_{0,0}$. The latter are still given by \eqref{eq: DT singular}, but with $\Delta_3$ replaced by $\oDelta_+$, so that the pole terms there are now evaluated only a distance $\oDelta_+-\Delta_1-\Delta_2=\sigma c^{-1/2}$ from the pole. The anomalous dimension of the double trace is then dominated by its pole term,
\begin{align}
  \oDelta_\DT-\Delta_1-\Delta_2 = -\frac{\sigma^2}{c\,(\oDelta_+-\Delta_1-\Delta_2)}+\dots = -\frac{\sigma}{c^{1/2}}+\dots\,,
\end{align}
which is precisely the dimension of $\cO_-$ in \eqref{eq: conf dim answer}. So in the EFT with shifted mass, $\cO_-$ is the double trace $[\cO_1\cO_2]_{0,0}$, whose dimension is shifted by its coupling to $\phi_3$ by the opposite amount to that of $\cO_+$.

\section*{Acknowledgements}

I'd like to thank Ofer Aharony, Nikolay Bobev, Alejandra Castro, Shai Chester, Jesse van Muiden, and Hynek Paul for helpful discussions. Claude Opus 5.5 and Fable 5.2 (Anthropic) were used for proofreading, checking signs and normalisations, and literature review. All prose is regrettably mine. This includes the em-dashes in the abstract. I am supported by UK Engineering and Physical Sciences Research Council grant number EP/Z000106/1.

\appendix

\section{1-loop correction to propagator}\label{app: loop}

In this appendix we compute the leading large $c$ behaviour of the 1-loop corrections \eqref{eq: loop} and \eqref{eq: loop again} to the $\phi_3$ propagator, first by a unitarity argument, and then directly. We work in the reorganised EFT, in which the operator dual to $\phi_3$ has dimension
\begin{align}
  \widetilde\Delta_3 = \Delta_1+\Delta_2+\delta\,,
\end{align}
with $\delta\to0$ at large $c$. In Case A, $\delta=\gamma/c$, while in Case B, $\delta=\gamma\, c^{-(1+\beta)}$. We denote by $X$ the operator dual to $\phi_3$, normalised at tree level, i.e.\ with unit coefficient of $\cO_3$, so that its tree-level 2-point function is $|x-y|^{-2\widetilde\Delta_3}$. We will show that the 1-loop diagram contributes
\begin{align}
  \frac{\sigma^2}{c\,\delta^2}\,\frac{1}{|x-y|^{2\widetilde\Delta_3}}+\dots
  \label{eq: loop general}
\end{align}
to this 2-point function, where the ellipsis denotes terms suppressed at large $c$. For $\delta=\gamma/c$ and $\delta=\gamma\, c^{-(1+\beta)}$, this gives \eqref{eq: loop} and \eqref{eq: loop again} respectively.

\subsection{Unitarity}

Cutting the 1-loop diagram through its two internal lines puts a $\phi_1\phi_2$ pair on shell, so its contribution is a sum over $\phi_1\phi_2$ two-particle states, each weighted by the square of its tree-level coupling to $\phi_3$ \cite{Fitzpatrick:2011dm,Aharony:2016dwx}. The same structure is manifest in the spectral representation of the bubble diagram, which has poles at the dimensions of the double-trace operators \cite{Penedones:2010ue,Giombi:2017hpr,Carmi:2019ocp}. For small $\delta$, this sum is dominated by the lowest such state, the double trace $[\cO_1\cO_2]_{0,0}$, which is nearly degenerate with $\phi_3$. All other two-particle states lie an $O(1)$ distance away in dimension, and give contributions suppressed by $1/c$.

In CFT language, the statement is the following. At leading order, $X$ is a combination of the single trace $\cO_3$ and the double trace $\cO_\DT$,
\begin{align}
  X = \cO_3 + t\,\cO_\DT + \dots\,,
\end{align}
with the coefficient of $\cO_3$ equal to $1$ by our choice of normalisation. The coefficient $t$ is fixed by the tree-level 3-point function. Indeed, $\langle\cO_1\cO_2\cO_\DT\rangle$ is given at leading order by GFFT, with unit coefficient, while $\langle\cO_1\cO_2\cO_3\rangle$ is suppressed by $c^{-1/2}$, so the 3-point coefficient of $X$ is $t$ at leading order. On the other hand, the tree-level 3-point coefficient is $\lambda_{123}/c^{1/2}$, with $\lambda_{123}$ given by \eqref{eq: OPE coeff} at $\Delta_3=\widetilde\Delta_3$. Since $\sigma$ is the residue of $\lambda_{123}$ at $\Delta_3=\Delta_1+\Delta_2$, we find
\begin{align}
  t = \frac{\sigma}{c^{1/2}\,\delta}+\dots\,.
\end{align}
Since $\cO_3$ and $\cO_\DT$ are orthonormal at leading order, the 2-point function of $X$ is then
\begin{align}
  \langle X(x)X(y)\rangle = \langle \cO_3(x)\cO_3(y)\rangle + t^2\,\langle \cO_\DT(x)\cO_\DT(y)\rangle + \dots = \frac{1+t^2}{|x-y|^{2\widetilde\Delta_3}}+\dots\,.
\end{align}
The first term is the tree-level diagram, and the second is the 1-loop diagram. Cutting the latter through its internal lines indeed leaves two copies of the tree-level 3-point coupling, joined by the GFFT 2-point function of $\cO_\DT$. Since $t^2 = \sigma^2/(c\,\delta^2)$, this is \eqref{eq: loop general}.

\subsection{Direct computation}

The same result follows from a direct computation, using Hamiltonian perturbation theory in global AdS \cite{Fitzpatrick:2010zm}. We write its metric as
\begin{align}
  ds^2 = \frac{1}{\cos^2\rho}\left(-d\tau^2+d\rho^2+\sin^2\rho\,d\Omega_{d-1}^2\right),
\end{align}
so that energies are scaling dimensions. In terms of the canonically normalised fields $\Phi_i=\eta^{1/2}\phi_i$, the cubic interaction relevant here is
\begin{align}
  H_\text{int} = \frac{c'_{123}}{\eta^{1/2}}\int d^dx\,\sqrt{-g}\,\Phi_1\Phi_2\Phi_3\,.
\end{align}
The lowest mode of a scalar dual to an operator of dimension $\Delta$ has energy $\Delta$ and wavefunction $e^{-i\Delta \tau}\psi_\Delta(\rho)$, where
\begin{align}
  \psi_\Delta(\rho) = N_\Delta\cos^\Delta\rho\,,\qquad N_\Delta^2 = \frac{\Gamma(\Delta)}{2\pi^{d/2}\,\Gamma\big(\Delta-\frac{d}{2}+1\big)}\,,
\end{align}
normalised with respect to the Klein--Gordon inner product \cite{Balasubramanian:1998sn}. Let $|\phi_3\rangle$ be the one-particle state with $\phi_3$ in its lowest mode, and $|\phi_1\phi_2\rangle$ the two-particle state with both $\phi_1$ and $\phi_2$ in their lowest modes. The latter is the lowest-energy two-particle state, and is therefore a primary: it is the state dual to $[\cO_1\cO_2]_{0,0}$. Their matrix element is an elementary integral,
\begin{align}
  V \equiv \langle\phi_1\phi_2|H_\text{int}|\phi_3\rangle = \frac{c'_{123}}{\eta^{1/2}}\,\pi^{d/2}\,N_{\Delta_1}N_{\Delta_2}N_{\widetilde\Delta_3}\,\frac{\Gamma\big(\frac{\Delta_1+\Delta_2+\widetilde\Delta_3-d}{2}\big)}{\Gamma\big(\frac{\Delta_1+\Delta_2+\widetilde\Delta_3}{2}\big)}\,.
\end{align}
At leading order at large $c$ we may set $\widetilde\Delta_3=\Delta_1+\Delta_2$. Comparing with \eqref{eq: sigma} and \eqref{eq: eta c}, we then find
\begin{align}
  V = -\frac{\sigma}{c^{1/2}}\,.
\end{align}

The 1-loop diagram is second-order perturbation theory in $H_\text{int}$. In particular, at this order the one-particle state is corrected to
\begin{align}
  |\phi_3\rangle + \sum_n \frac{\langle n|H_\text{int}|\phi_3\rangle}{\widetilde\Delta_3-E_n}\,|n\rangle + \dots = |\phi_3\rangle + \frac{V}{\delta}\,|\phi_1\phi_2\rangle + \dots\,,
\end{align}
where the sum runs over multi-particle states $|n\rangle$ of energy $E_n$, and only the near-degenerate state $|\phi_1\phi_2\rangle$ contributes at leading order. The norm of this state, which gives the coefficient of the 2-point function of $X$, is $1+V^2/\delta^2+\dots$, reproducing \eqref{eq: loop general}. Although $V/\delta$ is not small, no higher order in $V/\delta$ is neglected here: since $\widetilde\Delta_3$ is the exact energy, $|\phi_3\rangle+(V/\delta)|\phi_1\phi_2\rangle$ is the exact eigenstate of the Hamiltonian restricted to these two states. In particular, higher orders in $H_\text{int}$ change neither this norm nor the ratio $V/\delta$ of the two components, which up to a sign is the 3-point coefficient $\sigma/(c^{1/2}\delta)$ of $X$. Equivalently, in the normalisation of the $\phi_3$ propagator, the chain of such loops reduces the residue at this pole from $1$ to $1/(1+V^2/\delta^2)$, and the $\phi_3$ leg of the 3-point diagram carries the same factor. The full 1-loop diagram also shifts the mass of $\phi_3$, through UV divergences and through the finite self-energy $V^2/\delta$ from the state $|\phi_1\phi_2\rangle$. Both are absorbed into $\widetilde\Delta_3$. What is left is the correction \eqref{eq: loop general} to the norm, which is finite and comes entirely from $|\phi_1\phi_2\rangle$.

Finally, we note that the same matrix element gives the main result of this paper directly. At extremality, $|\phi_3\rangle$ and $|\phi_1\phi_2\rangle$ are exactly degenerate, and first-order degenerate perturbation theory diagonalises $H_\text{int}$ on their span,
\begin{align}
  H_\text{int}\Big|_{\{|\phi_3\rangle,\,|\phi_1\phi_2\rangle\}} = \begin{pmatrix}0&V\\V&0\end{pmatrix}.
\end{align}
The eigenstates are $(|\phi_1\phi_2\rangle\pm|\phi_3\rangle)/\sqrt2$, with energies $\Delta_3\pm V$. Since $V=-\sigma c^{-1/2}$, their energies are $\Delta_3\mp\sigma c^{-1/2}$. Moreover, the tree-level 3-point coefficient of $X$ is $\sigma/(c^{1/2}\delta)$, while the state above has relative coefficient $V/\delta$, of the opposite sign, so $\cO_3$ and $\cO_\DT$ create $|\phi_3\rangle$ and $|\phi_1\phi_2\rangle$ with opposite signs. The eigenstates $(|\phi_1\phi_2\rangle\pm|\phi_3\rangle)/\sqrt2$ are therefore created by $\cO_\mp$, and this reproduces \eqref{eq: OPE coeff answer} and \eqref{eq: conf dim answer}, sign included.

\bibliographystyle{JHEP}
\bibliography{refs}

\end{document}